\documentclass[11pt]{article}

\usepackage[final]{acl}

\usepackage{times}
\usepackage{latexsym}

\usepackage[T1]{fontenc}

\usepackage[utf8]{inputenc}

\usepackage{microtype}

\usepackage{inconsolata}

\usepackage{amsmath}
\usepackage{graphicx}
\usepackage{booktabs}       
\usepackage{multirow}       
\usepackage{subcaption}     
\usepackage{makecell}       
\usepackage{placeins}       
\usepackage{tcolorbox}      
\tcbuselibrary{breakable}
\graphicspath{{figures/}}

\newcommand{\modelname}{\textsc{Reflect and Retrieve}}

\newcommand{\best}[1]{\textbf{#1}}
\newcommand{\imgonly}{Image-Only}
\newcommand{\desconly}{Desc.-Only}
\newcommand{\imgdesc}{Image+Desc.}
\newcommand{\claudeexp}{Claude Sonnet~4.5}
\newcommand{\qwenexp}{Qwen3-VL~235B}
\title{Reflect and Retrieve: Multimodal Agentic Retrieval with Reflection and Query Agents for Document Search}

\author{
\textbf{Tryambak Gangopadhyay}, \textbf{Md Sirajus Salekin}, \textbf{Yiyue Qian}, \\ \textbf{Nkechinyere Agu}, \textbf{Shinan Zhang}, \textbf{Rinne Han}\\ 
        Amazon Web Services}

\begin{document}

\maketitle
\begingroup
\renewcommand{\thefootnote}{}
\footnotetext{\textit{Accepted to the Workshop on Document Intelligence and Understanding
(DocInsights) at EMNLP 2026.}}
\endgroup
\begin{abstract}
Retrieving relevant pages from visually rich documents, with evidence in
charts, tables, and figures rather than body text, remains difficult: a
single-pass query against a fixed index misses content in visual elements, and
reordering the same candidates cannot recover a page never retrieved. We propose
Reflect and Retrieve, an agentic retrieval approach centered on a Reflection
Agent. After an initial page-level retrieval, the agent uses a multimodal large
language model to visually reason over the retrieved page images, judge whether
the evidence is sufficient, and, when gaps remain, an orchestrator issues targeted
follow-up retrievals to recover the missing pages. Evaluating on two benchmarks,
MMDocIR and ViDoRe V3, the Reflection Agent delivers the dominant agentic gain: it
is the only configuration to beat single-step retrieval for every reasoning model
on both, improving Recall@N from 0.628 to 0.663 on MMDocIR and 0.566 to 0.644 on
ViDoRe V3. The improvement comes from recovering relevant pages absent in initial retrieval. Our approach indicates a clear design order: selecting an
optimal embedding approach for the retrieval tool is the first step, after which the
Reflection Agent contributes more value than a query decomposition agent,
positioning visual reflection as the key component for document search.

\end{abstract}

\begin{figure*}[t]
\vspace{-0.1in}
  \centering
  \includegraphics[width=1.0\textwidth]{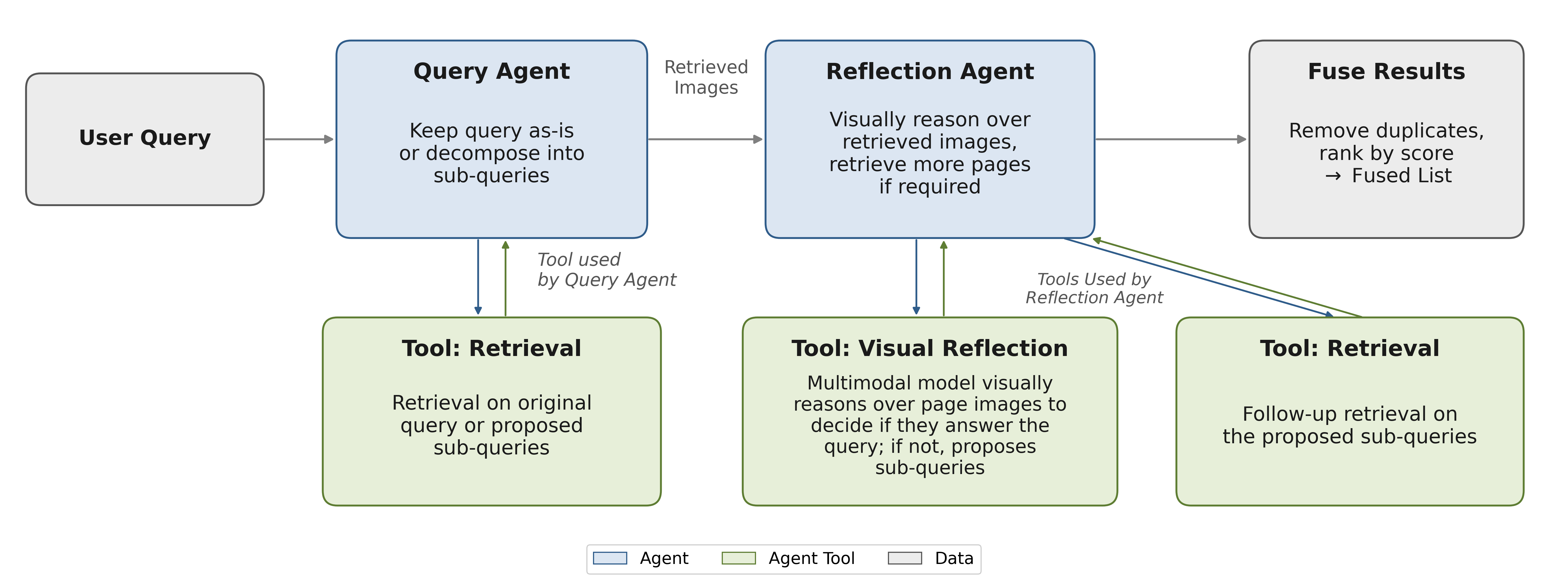}
  \caption{Reflect and Retrieve workflow centered on Reflection Agent. The Query Agent first keeps the user
    query as-is or decomposes it and retrieves an initial set of page images, which
    are sent to the Reflection Agent. The reflection agent calls a \texttt{visual reflection}
    tool, which uses a multimodal model to visually reason over the page images to
    decide whether they answer the query and, if not, proposes sub-queries; a
    \texttt{retrieval} tool then issues follow-up retrievals on those sub-queries.
    All retrieved items are fused by removing duplicates and ranking by score into
    the final fused list.}
  \label{fig:query_reflection_workflow}
\end{figure*}

\section{Introduction}
Real-world documents convey information through charts, tables, diagrams, and page
layout as much as through text: financial reports present results in bar charts,
research papers embed findings in figures, and contracts organize obligations in
tables. Retrieval-Augmented Generation (RAG) systems that rely on extracted
text~\citep{lewis2020rag,qian2026brick,li2025verification,cheng2026survey,mishra2026sok} lose this visual context. Page-level retrieval, which
returns the most relevant pages for a query, is a natural granularity that
preserves the full multimodal content of each page~\citep{dong2025mmdocir, faysse2025colpali}.

Recent work makes substantial progress here.
ColPali~\citep{faysse2025colpali} introduces late-interaction retrieval directly
from page images using a vision-language model (VLM), and
VisRAG~\citep{yu2025visrag} reports 20 to 40\% end-to-end gains over text-only RAG
by embedding pages as images; other approaches embed VLM-generated page
descriptions~\citep{dong2025mmdocir, ma2024dse}. All treat retrieval as a
\emph{single-step} operation: embed the query, return the top-$K$, and stop. This one-shot paradigm caps performance: our best single-step configuration reaches only 0.628 Recall@N on MMDocIR and 0.566 on ViDoRe~V3, with no mechanism to detect or recover from retrieval failures.

In parallel, the agentic RAG literature ~\cite{li2026survey,zhao2026retrieval} shows that iterative, self-correcting
retrieval improves accuracy in text-only settings: Self-RAG~\citep{asai2024selfrag}
decides when to retrieve and self-critiques via reflection tokens, Corrective
RAG~\citep{yan2024crag} adds a retrieval evaluator that triggers corrective actions
when confidence is low, Adaptive-RAG~\citep{jeong2024adaptiverag} routes queries by
complexity, and a recent survey~\citep{singh2025agenticrag} identifies reflection,
planning, tool use, and multi-agent collaboration as core patterns. These methods
operate exclusively on text and cannot inspect a retrieved chart, table, or diagram
to judge its relevance, a fundamental limitation for multimodal documents.

We propose \textbf{\modelname{}}, an agentic retrieval approach for multimodal
page-level document search with three components: (1)~a \emph{retrieval tool}, whose optimal embedding strategy and VLM we first
identify; (2)~a \emph{Query Agent} that decomposes or refines queries before
retrieval; and (3)~a multimodal \emph{Reflection Agent} that visually inspects the
retrieved page images and decides whether to accept them or issue targeted
follow-up retrievals. The Reflection Agent is the key differentiator: by
\emph{seeing} the retrieved pages rather than only reading their text, it detects
content gaps that text-only evaluation misses.
Across enterprise document-search deployments in hospitality, security services, finance, and healthcare, first-pass retrieval repeatedly missed evidence inside charts, tables, and drawings that reranking cannot recover. Reflect and Retrieve emerged from those engagements: optimize the embedding strategy first, then add agentic retrieval with reflection and query agents.
Our contributions are threefold: (1)~a controlled comparison of five embedding
configurations on two benchmarks to find optimal retrieval tool settings, establishing that VLM-generated descriptions
outperform image-only embeddings by +16.7 to +19.7 Recall points;
(2)~the \modelname{} architecture, which introduces a multimodal Reflection Agent
that delivers consistent gains (+3.4 to +7.9 points) on both benchmarks while
query decomposition helps conditionally; and 3)~a systematic study of agentic retrieval across five
backbone LLMs on MMDocIR (1,658 queries) and ViDoRe~V3 (1,487 queries) that yields
practical guidance on when each agent helps, with a design distilled from production multimodal-search systems we built for enterprise customers.

\section{Related Work}
\textbf{Multimodal Document Retrieval:} LLMs have rapidly advanced through large-scale pretraining
and few-shot learning, and efficient open-model
development~\citep{xue2026inference,ma2026non,ma2025llm,qian2025enhancing}, providing increasingly capable
backbones for retrieval-augmented systems. Traditional retrieval discards visual signals by operating on extracted
text~\citep{lewis2020rag}. Recent methods embed pages directly as images:
ColPali~\citep{faysse2025colpali} adapts ColBERT~\citep{khattab2020colbert}
late-interaction to page images, DSE~\citep{ma2024dse} uses single-vector
screenshot embeddings, VLM2Vec~\citep{jiang2025vlm2vec} trains VLMs as
multimodal encoders, and VisRAG~\citep{yu2025visrag} reports 20 to 40\% gains
over text-only RAG. Alternatively, embedding VLM-generated page descriptions
yields strong results~\citep{dong2025mmdocir}, with extensions to cross-modal
and multi-page settings~\citep{li2025docmmir, cho2025m3docrag, dong2025mmdocrag}.
All treat retrieval as single-step with no self-correction mechanism.

\textbf{Agentic and Iterative Retrieval:} With the flourishing development of agent systems~\cite{ma2026autodata,qian2026judgepanel,qian2026collabeval,song2025learning}, a growing body of work makes retrieval adaptive and self-correcting.
Self-RAG~\citep{asai2024selfrag} uses reflection tokens to decide when to retrieve
and to assess relevance; Corrective RAG~\citep{yan2024crag} adds a retrieval
evaluator that triggers corrective actions when confidence is low;
Adaptive-RAG~\citep{jeong2024adaptiverag} routes queries by complexity; and
Auto-RAG~\citep{yu2024autorag} plans multi-turn retrieval autonomously. On the
query side, HyDE~\citep{gao2023hyde} retrieves with a hypothetical answer document,
and RAPTOR~\citep{sarthi2024raptor} builds recursive passage trees. A recent
survey~\citep{singh2025agenticrag} distils four agentic patterns: reflection,
planning, tool use, and multi-agent collaboration. All of these operate in the text
domain and cannot inspect charts, tables, or diagrams. \modelname{} bridges this
gap with a multimodal Reflection Agent that judges relevance from the page image
itself, for example verifying that a retrieved financial page actually contains the
queried chart rather than merely sharing keywords, a capability no prior agentic
retrieval system provides.

\section{Method: Reflect and Retrieve}
\label{sec:method}
\modelname{} places agents on top of a shared retrieval tool backed by a dense
vector index. We describe the tool, then the two agents and their composition.

\subsection{Retrieval Tool}
\label{sec:retrieval-tool}

The retrieval tool performs a single-step nearest neighbour search over a dense
vector index. Its central design variable is the modality of the indexed page
representation, governed by two dimensions: (i)~the VLM used to generate a per-page
textual description, and (ii)~the embedding strategy applied to each page.

Each page is described by a VLM in up to 1,600 tokens using a structured prompt (Appendix~\ref{sec:vlm_prompt}). We compare \textbf{\claudeexp{}} and \textbf{\qwenexp{}}, both receiving the same prompt. 
We derive three variants using Amazon Nova Multimodal Embeddings (1,024-d):
\textbf{\imgonly} from the raw page image;
\textbf{\desconly} from VLM-generated descriptions; and
\textbf{\imgdesc} from both jointly.

When the retrieval tool is called multiple times (as the query was decomposed
or because the Reflection Agent issued follow-up retrievals), the returned lists
are \emph{fused}: concatenated, sorted by descending cosine similarity score, and
deduplicated by page identity, yielding a ranked list of up to $N$ unique
pages. Each retrieval call returns the top $k = 10$ pages; we use this cutoff in every scenario.

\subsection{Reflection Agent}
\label{sec:reflection-agent-method}

The Reflection Agent is the core of our approach (Figure~\ref{fig:query_reflection_workflow}).
It operates downstream of an
initial retrieval and performs \emph{multimodal} reasoning over the retrieved page
images (the standalone reflection workflow is shown in
Appendix Figure~\ref{fig:reflection-agent-workflow}). It comprises two components:
an \textbf{orchestrator} agent that coordinates the workflow, and a
\texttt{visual\_reflection} tool, backed by a multimodal LLM, that inspects page
images and returns a retrieval adequacy verdict.

Initial retrieval first produces a ranked list of $k$ page
images. The orchestrator passes these images together with the user query to the
\texttt{visual\_reflection} tool, which visually reasons over the rendered pages
and returns either an \emph{adequate} verdict, indicating the set sufficiently
covers the query and triggering immediate output, or a \emph{not adequate} verdict
accompanied by up to two refined sub-queries that target the identified gaps. In
the latter case the orchestrator issues follow-up retrieval calls on the suggested
sub-queries, and all items (initial retrieval plus follow-ups) are fused and ranked by score.

By reasoning over rendered page images along with
the user query, the reflection agent detects visual gaps, for example a chart
referenced in the query but absent from the retrieved pages, and formulates
targeted follow-up queries to recover the missing pages. To bound latency and
cost, the agent is limited to at most two \texttt{visual\_reflection} calls and
two follow-up retrieval calls per question. We decouple the orchestrator (fixed to
Claude Haiku~4.5 for efficiency) from the \texttt{visual\_reflection} model (swept
across four multimodal LLMs of varying capacity). We provide the
orchestrator and \texttt{visual\_reflection} prompts in
Appendix.

\subsection{Query Agent}
\label{sec:query-agent-method}

The Query Agent is a text-only LLM that uses the retrieval tool. 
For each user query it chooses one of two actions: (A)~\emph{pass-through}, issuing the
query unchanged as a single retrieval call, or (B)~\emph{decomposition}, splitting
a multi-faceted query into at most two sub-queries and issuing one retrieval call
each. With $m \le 2$ (sub-)queries the fused list holds up to $N = m \times k$ items
before deduplication. The agent only retrieves: it never answers from its own
knowledge, rephrases beyond decomposition, or summarizes the returned pages. We
evaluate it by sweeping the backbone LLM across five models of varying capacity;
The query agent prompt appear in Appendix. 

\subsection{Query and Reflection Agent}
\label{sec:full-pipeline-method}

In the most agentic configuration, the two agents are composed sequentially: the
Query Agent first rewrites and potentially decomposes the query to produce a seed
retrieval set, and the Reflection Agent then reviews and augments that set through
visual inspection (Figure~\ref{fig:query_reflection_workflow}). This
configuration tests whether query decomposition provides gains complementary to
the reflection loop.


\section{Experimental Setup}
\label{sec:experiments}

\subsection{Datasets}
\label{sec:datasets}
We evaluate on two page-level visual document retrieval benchmarks; each question
references one or more ground-truth (GT) page images, and a retrieval is scored by
how well its returned page set covers those GT pages.
\textbf{MMDocIR}~\citep{dong2025mmdocir} provides 1,658 questions over 313 source
documents spanning 10 professional domains (academic papers, financial reports,
news, laws, guidebooks, and others). 81\% of questions have exactly one GT page
(mean 1.27), making it primarily a ``find the single right page'' task.
\textbf{ViDoRe~V3}~\citep{loison2026vidore} is a page-level benchmark with
human-verified annotations spanning 5 enterprise domains (finance, HR, industrial,
pharmaceuticals, computer science). It ships each query in six languages; we use
the English subset of 1,487 queries over 96 source documents and 12,968 pages. Its
GT density is roughly 4 times that of MMDocIR (mean 5.09 pages per question;
only 25\% of questions are single page), making it a multi-page retrieval
challenge. Per-domain question and page
counts for both benchmarks are given in Tables~\ref{tab:dataset_stats}
and~\ref{tab:vidore_dataset_stats_vidore}.

\subsection{Evaluation Metrics}
\label{sec:metrics}
All scenarios are scored on the fused, deduplicated ranked list of page images,
formed by concatenating the per-query retrieval blocks, sorting by descending k-NN
cosine similarity, and keeping the first occurrence of each page. For single step
retrieval no fusion is needed, so the list has length $k$; agentic scenarios add
pages, so the realized list length $N$ can exceed $k$. We report six standard
information retrieval metrics computed against this list: \textit{Recall@N}
(primary), \textit{Precision@N}, \textit{F1@N}, \textit{NDCG@N}, \textit{MAP}, and
\textit{MRR}, all at $k{=}10$ in the main body. 
We use $k{=}10$ because ViDoRe~V3
averages 5.09 ground-truth pages per question; MMDocIR (mean 1.27 ground-truth pages) is unaffected by this
choice, and a common $k$ keeps the two benchmarks directly comparable.
Unless stated otherwise, a reported
value is the \textit{micro} (per-question) average, computed per question then
averaged with equal weight over all questions.
Because the fused list length grows for agentic scenarios, we report the
average fused $N$ alongside \textit{Recall@N}.

\subsection{Models and Implementation}
\label{sec:models}
All indexes use Amazon Nova Multimodal Embeddings at 1,024 dimensions over
OpenSearch Serverless with an HNSW index (cosine similarity).
Per-page descriptions are generated by one of two VLMs, \claudeexp{} and
\qwenexp{}. For the agentic scenarios we sweep five backbone LLMs for the Query
Agent: Claude Haiku~4.5, Claude Sonnet~4.6, Claude
Opus~4.8, Qwen3-VL~235B, and Qwen3-Next~80B. For the Reflection
Agent the orchestrator is fixed to Claude Haiku~4.5 and the
\texttt{visual\_reflection} model is swept across four multimodal models:
Haiku~4.5, Sonnet~4.6, Opus~4.8, and Qwen3-VL~235B. We fix the per-call retrieval
cutoff at $k{=}10$ and cap the Query Agent at two sub-queries and the Reflection
Agent at two \texttt{visual\_reflection} calls and two follow-up retrievals.

\section{Results}
\label{sec:results}

\subsection{Retrieval Tool Optimization (Single-Step Retrieval)}
\label{sec:single-step-results}
\label{sec:single-step}

We first evaluate the five embedding configurations in single-step retrieval mode,
where each query is embedded once and the top-$k$ nearest neighbours are returned
directly. This identifies the optimal retrieval tool that  agentic workflows will use.

\begin{table*}[t]
\vspace{0.1in}
\centering
\small
\setlength{\tabcolsep}{6pt}
\begin{tabular}{l l rrrr}
\toprule
\textbf{VLM} & \textbf{Strategy} &
\textbf{R@N} & \textbf{NDCG} & \textbf{MAP} & \textbf{MRR} \\
\midrule
\multicolumn{6}{l}{\textit{MMDocIR ($N{=}1{,}658$)}} \\
\midrule
N/A              & \imgonly  & 0.461 & 0.342 & 0.297 & 0.317 \\
\cmidrule(l){1-6}
\multirow{2}{*}{\claudeexp}
                 & \desconly & \best{0.628} & \best{0.505} & \best{0.455} & \best{0.486} \\
                 & \imgdesc  & 0.598 & 0.478 & 0.429 & 0.456 \\
\cmidrule(l){1-6}
\multirow{2}{*}{\qwenexp}
                 & \desconly & 0.591 & 0.470 & 0.423 & 0.449 \\
                 & \imgdesc  & 0.595 & 0.469 & 0.420 & 0.447 \\
\midrule
\multicolumn{6}{l}{\textit{ViDoRe V3 ($N{=}1{,}487$)}} \\
\midrule
N/A              & \imgonly  & 0.369 & 0.321 & 0.231 & 0.417 \\
\cmidrule(l){1-6}
\multirow{2}{*}{\claudeexp}
                 & \desconly & \best{0.566} & \best{0.511} & \best{0.399} & \best{0.624} \\
                 & \imgdesc  & 0.519 & 0.462 & 0.352 & 0.572 \\
\cmidrule(l){1-6}
\multirow{2}{*}{\qwenexp}
                 & \desconly & 0.516 & 0.463 & 0.349 & 0.588 \\
                 & \imgdesc  & 0.511 & 0.450 & 0.338 & 0.562 \\
\bottomrule
\end{tabular}
\caption{%
  Single-step retrieval \textit{Recall@N}.
  \best{Bold} = best per benchmark.
  \desconly{} with \claudeexp{} is optimal embedding approach and used in the retrieval tool for agentic retrieval experiments.
}
\label{tab:macro_micro}
\end{table*}

\begin{table*}[t]
\vspace{-0.1in}
\centering
\small
\setlength{\tabcolsep}{5pt}
\begin{tabular}{l r r r r r r r}
\toprule
\textbf{visual\_reflection} & \textbf{R@N} & \textbf{NDCG} & \textbf{MAP} & \textbf{MRR} & \textbf{Fused N} & \textbf{Cost/q (\$)} & \textbf{Time/q (s)} \\
\midrule
\multicolumn{8}{l}{\textit{MMDocIR (baseline R@N = 0.628)}} \\
\midrule
\best{Sonnet 4.6}  & \best{0.663} & \best{0.521} & \best{0.467} & \best{0.495} & 13.25 & 0.076 & 30.3 \\
Opus 4.8           & 0.659 & 0.519 & 0.465 & 0.492 & 12.90 & 0.093 & 33.5 \\
Qwen3-VL 235B      & 0.653 & 0.508 & 0.452 & 0.481 & 13.43 & 0.044 & 27.7 \\
Haiku 4.5          & 0.650 & 0.505 & 0.450 & 0.478 & 13.34 & 0.048 & 24.1 \\
\midrule
\multicolumn{8}{l}{\textit{ViDoRe V3 (baseline R@N = 0.566)}} \\
\midrule
\best{Opus 4.8}    & \best{0.644} & 0.496 & 0.364 & 0.571 & 18.73 & 0.080 & 37.7 \\
Qwen3-VL 235B      & 0.632 & 0.490 & 0.361 & 0.568 & 18.12 & 0.039 & 34.1 \\
Sonnet 4.6         & 0.608 & \best{0.503} & \best{0.379} & \best{0.596} & 15.74 & 0.055 & 36.0 \\
Haiku 4.5          & 0.601 & 0.498 & 0.376 & 0.587 & 14.69 & 0.036 & 22.0 \\
\bottomrule
\end{tabular}
\caption{%
  Reflection Agent \textit{Recall@N}, with rank-aware metrics (NDCG@N, MAP, MRR)
  and per-query cost and latency.
  The orchestrator is fixed to Haiku~4.5; the \texttt{visual\_reflection} model is
  swept. Fused N is the average deduplicated list length after follow-up
  retrievals. \best{Bold} = best per benchmark (Recall@N determines the
  leading configuration; the best value in each rank-aware column is also bolded).
  Per-domain breakdowns are in Appendix Tables~\ref{tab:reflection_perdomain_mmdocir}
  and~\ref{tab:reflection_perdomain_vidore}.
}
\label{tab:reflection-agent}
\end{table*}

Table~\ref{tab:macro_micro} presents the single-step retrieval results. The most
striking finding is the dominance of text based embeddings: \desconly{} under
\claudeexp{} outperforms \imgonly{} by 16.7 Recall points on MMDocIR (0.461 to
0.628) and 19.7 points on ViDoRe~V3 (0.369 to 0.566), the largest single gain in
the entire pipeline. Fusing image and text signals does not help: \imgdesc{}
trails \desconly{} by 3.0 (MMDocIR) and 4.7 (ViDoRe) Recall points, suggesting that
averaging the two vectors at 1,024 dimensions dilutes the text signal rather than
complementing it. VLM quality also proves consequential: \claudeexp{} descriptions
yield 3.8 (MMDocIR) and 5.0 (ViDoRe) Recall points over \qwenexp{} under identical
conditions, a gap attributable solely to description quality, since \imgonly{}
does not depend on the VLM. The three embedding strategies are illustrated in Appendix (Figure~\ref{fig:embedding_strategies}), and the full per-metric results are
repeated in Appendix (Table~\ref{tab:macro_micro_appendix}). Based on these results, we fix
the \desconly{} (\claudeexp{}) index as the retrieval tool for all subsequent
agentic experiments.


\subsection{Reflection Agent}
\label{sec:reflection-results}
\label{sec:agentic-results}

Having fixed \desconly{} (\claudeexp) as the optimal embedding strategy
(Section~\ref{sec:single-step-results}), we evaluate the Reflection Agent on top of
it. The orchestrator is fixed to Claude Haiku~4.5 and the
\texttt{visual\_reflection} model is swept across four multimodal models; all
configurations share the same index and $k{=}10$, so the only variable is the
visual reasoning model.

Table~\ref{tab:reflection-agent} reports the results. Recall@N is our primary
selection metric; the leading \texttt{visual\_reflection} model per benchmark is
therefore Sonnet~4.6 on MMDocIR and Opus~4.8 on ViDoRe~V3. We report NDCG@N, MAP,
and MRR alongside for completeness. On ViDoRe~V3 these rank-aware metrics favor
Sonnet~4.6, but we select Opus~4.8 on the basis of the primary Recall@N metric.
On \textbf{both} benchmarks,
\emph{every} \texttt{visual\_reflection} model beats the single-step baseline. On
MMDocIR the gains range from +0.022 (Haiku~4.5) to +0.034 (Sonnet~4.6); on
ViDoRe~V3 they range from +0.035 (Haiku~4.5) to +0.079 (Opus~4.8). This is the only
configuration that reliably exceeds the non-agentic baseline for every reasoning
model on both benchmarks.

The improvement comes from \emph{recovering relevant pages the first pass misses}.
When the visual evaluator judges the seed set inadequate, it issues targeted
follow-up retrievals that surface ground-truth pages absent from the original
top-10, expanding the fused list to 12.90–13.43 pages on average on MMDocIR and 14.69-18.73 on ViDoRe V3. The gain is not merely an effect of the longer list: for example, single-step retrieval at $k{=}13$ reaches only 0.648 on MMDocIR, still
below the reflection agent's 0.663 at a comparable fused length of 13 pages. The
gain scales with how effectively each evaluator drives this
recovery: the two strongest models on ViDoRe (Opus~4.8 and Qwen3-VL~235B) surface
the most relevant pages (fused N near 18 to 19). The visual modality is essential: inspecting page images
lets the agent detect missing charts, tables, and figures that text-only query
rewriting cannot reason about.

The advantage of reflection is not confined to a small retrieval budget. At a
larger budget of $k{=}30$, where single-step already recovers substantially more
pages, adding the Reflection Agent on the same retrieval tool still improves
Recall on both benchmarks (0.7095 to 0.7424 on MMDocIR and 0.7075 to 0.7756 on
ViDoRe~V3; Appendix Table~\ref{tab:reflection_k30}), confirming the gain is not an
artifact of the small-$k$ regime.

Table~\ref{tab:reflection-agent}
reports the per-query cost and latency of each configuration: the Reflection Agent
adds one to two multimodal calls, costing \$0.036 to \$0.093 and 22 to 38 seconds
per query. The
best evaluator per benchmark is not always the most expensive one: on MMDocIR, Sonnet~4.6
gives the top Recall at \$0.076/query, below Opus~4.8 (\$0.093), and the cheaper
Qwen3-VL and Haiku evaluators retain most of the gain at roughly half the cost while
also being faster. On ViDoRe~V3, Qwen3-VL~235B
achieves the second-best Recall (0.632, close to Opus~4.8's 0.644) while retaining
most of the benefit at roughly half the cost (\$0.039 vs \$0.080). The
recall-cost-latency trade-off, not recall alone, guide the choice of
visual model in deployment.

\subsection{Query and Reflection Agent}
\label{sec:full-pipeline-results}

We next study whether adding a Query Agent in front of the reflection loop yields
gains complementary to reflection. On its own, the Query Agent helps only
conditionally: on ViDoRe~V3, where questions average 5.09 ground-truth pages,
Claude Opus~4.8 is the one backbone to beat single-step (0.585, +0.020) by
decomposing multi-faceted queries into genuinely separable facets; on MMDocIR,
where 81\% of questions have a single ground-truth page, no backbone beats the
baseline and recall falls as decomposition rises. Full Query-Agent-only results
for both benchmarks are reported in Appendix (Tables~\ref{tab:query_agent_perdomain_mmdocir}
and~\ref{tab:query_agent_perdomain_vidore}). We
therefore place the Query Agent in front of the reflection loop with a
dataset-appropriate backbone. On ViDoRe~V3 we use Opus~4.8, its only backbone to
beat single-step. On MMDocIR the choice is more deliberate: the models that match
the single-step baseline (the Qwen backbones) do so precisely because they almost
never decompose (Appendix Table~\ref{tab:query-agent-overall}), leaving the query as-is, so
pairing them with reflection would simply reproduce reflection-alone and tell us
nothing. We therefore use Sonnet~4.6, the Claude backbone that decomposes
most often (22.6\% of queries), which provides a genuine test of whether feeding
the reflection loop a heavily decomposed seed set helps on this single-page
benchmark.

\begin{table}[t]
\vspace{-0.1in}
\centering
\small
\setlength{\tabcolsep}{4pt}
\begin{tabular}{l r r}
\toprule
\textbf{Configuration} & \textbf{R@N} & \textbf{Fused N} \\
\midrule
\multicolumn{3}{l}{\textit{MMDocIR}} \\
\midrule
Reflection (vr Sonnet 4.6)     & 0.663 & 13.25 \\
\makecell[l]{Query (QA Sonnet 4.6) +\\ Reflection (vr Sonnet 4.6)} & 0.653 & 14.43 \\
\midrule
\multicolumn{3}{l}{\textit{ViDoRe V3}} \\
\midrule
Reflection (vr Opus 4.8)       & 0.644 & 18.73 \\
\makecell[l]{\best{Query (QA Opus 4.8) +}\\ \best{Reflection (vr Opus 4.8)}} & \best{0.651} & 20.51 \\
\bottomrule
\end{tabular}
\caption{%
  Query and Reflection Agent \textit{Recall@N}, compared against the best reflection-alone
  configuration. QA denotes the Query Agent backbone. The Query Agent and the
  \texttt{visual\_reflection} model are both set to the dataset-matched best
  (Sonnet~4.6 on MMDocIR, Opus~4.8 on ViDoRe~V3); the orchestrator is Haiku~4.5.
  \best{Bold} = best per benchmark.
}
\label{tab:query-reflection}
\end{table}

Table~\ref{tab:query-reflection} shows that composing the two agents does not
improve substantially on reflection agent alone. On MMDocIR, the Query Agent feeds a more
decomposed seed set into the reflection loop but reaches 0.653, just below
reflection-alone (0.663): the extra decomposition does not help when most questions
have a single relevant page. On ViDoRe~V3, the composed pipeline reaches 0.651,
marginally above reflection-alone (0.644, +0.007) and above the Query Agent alone
(0.585), since the dataset rewards both decomposition and visual recovery. In both
cases the reflection loop accounts for nearly all of the agentic gain, and the
Query Agent contributes at most a small increment. The practical implication is
that the Reflection Agent is the component to invest in; a query decomposition
layer is optional and helps only when the queries have multi-faceted
information needs.

\begin{table}[t]
\vspace{-0.1in}
\centering
\small
\setlength{\tabcolsep}{4pt}
\begin{tabular}{l l r}
\toprule
\textbf{Stage} & \textbf{Best config.} & \textbf{R@N} \\
\midrule
\multicolumn{3}{l}{\textit{MMDocIR}} \\
\midrule
Single-step (\imgonly)  & N/A            & 0.461 \\
Single-step (\desconly) & \claudeexp     & 0.628 \\
Query Agent             & Qwen3-VL/Next  & 0.628 \\
\best{Reflection Agent} & \best{vr Sonnet 4.6} & \best{0.663} \\
Query + Reflection      & \makecell[l]{QA Sonnet 4.6,\\ vr Sonnet 4.6}  & 0.653 \\
\midrule
\multicolumn{3}{l}{\textit{ViDoRe V3}} \\
\midrule
Single-step (\imgonly)  & N/A            & 0.369 \\
Single-step (\desconly) & \claudeexp     & 0.566 \\
Query Agent             & Opus 4.8       & 0.585 \\
Reflection Agent        & vr Opus 4.8    & 0.644 \\
\best{Query + Reflection} & \makecell[l]{\best{QA Opus 4.8,}\\ \best{vr Opus 4.8}} & \best{0.651} \\
\bottomrule
\end{tabular}
\caption{%
  Progression from the weakest baseline to the best configuration on each
  benchmark, reporting \textit{Recall@N}. For Query + Reflection, QA denotes the Query Agent
  backbone (the \texttt{visual\_reflection} model is the dataset-best, as in
  Table~\ref{tab:query-reflection}).
  Optimizing the embedding (the \desconly{} index
  lifts Recall by +0.167 on MMDocIR and +0.197 on ViDoRe~V3 over \imgonly{}); on
  top of this optimized retrieval tool, the Reflection Agent adds a consistent gain on both benchmarks, while  additional Query Agents helps
  conditionally.
}
\label{tab:progression}
\end{table}

Table~\ref{tab:progression} traces the cumulative gains. Two design choices
compound. First, optimizing the embedding turns a weak image-only index into a
strong retrieval tool (+0.167 on MMDocIR, +0.197 on ViDoRe~V3). Second, on top of
this optimized tool the Reflection Agent recovers pages the first pass still
misses, and improves Recall for every reasoning model on
both benchmarks; the additional Query Agent contributes a smaller, conditional
gain. The full \modelname{} pipeline pairs the Reflection Agent with an
optimized retrieval tool, and a Query Agent in front.

\section{Conclusion}

We present \modelname{}, an agentic retrieval approach for multimodal document
search built around a multimodal Reflection Agent that visually reasons over
retrieved page images and recovers content the first pass misses. Through
systematic evaluation on two page-level benchmarks (MMDocIR and ViDoRe~V3), we
identify three actionable findings for practitioners deploying multimodal
retrieval systems. First, \emph{the retrieval tool must be optimized first}:
converting document pages to VLM-generated text descriptions before embedding
yields +16.7 to +19.7 Recall points over image-only embeddings, and
higher-quality VLMs produce better descriptions that directly improve retrieval.
Second, the \emph{Reflection Agent} on top of the
optimized retrieval tool, improves Recall (by +0.034 on MMDocIR and +0.079 on
ViDoRe~V3) and is the only configuration to beat single-step retrieval for every
reasoning model on both benchmarks, by visually inspecting retrieved pages and
issuing targeted follow-up retrievals for missing content. Single-step retrieval has no way to recognize or repair an
incomplete result set, whereas the Reflection Agent consistently recovers
relevant pages it leaves behind. Third, \emph{the Query Agent is a complementary
addition}: query decomposition helps when the corpus has multi-page ground truths requiring sub-queries, and adds a smaller increment on top of the
reflection loop. Together, \modelname{} uses a Reflection Agent with an
optimized retrieval tool, with an optional Query Agent in front, and we recommend
adopting them in that order.

\section*{Limitations}

Our evaluation uses English-language documents for a controlled comparison. The pipeline itself is language-agnostic: the query and reflection agents and the visual reflection tool are not English-specific, and the same setup applies by indexing documents in other languages; we leave multilingual evaluation to future work.
We have not explored alternative fusion strategies (for example, reciprocal rank
fusion or learned re-ranking) or late-interaction retrieval models that may
further improve performance of the retrieval tool.
All experiments use a single embedding model (Amazon Nova Multimodal
Embeddings at 1,024 dimensions); results may differ with other embedding
providers or higher-dimensional representations.

\section*{Ethical Considerations}

All experiments use publicly available benchmarks (MMDocIR, ViDoRe~V3) with no
personally identifiable information. The quantitative results reported here use offline public benchmarks (MMDocIR, ViDoRe V3) without live user traffic; the architecture itself is derived from production multimodal-search deployments, and the offline protocol is chosen for reproducibility on non-proprietary data. We acknowledge
that VLM-generated descriptions may introduce biases present in the underlying
language models; however, since descriptions are used solely as embedding inputs
(not surfaced to end users), the risk of downstream harm is limited in this
context.


\bibliography{custom}

@article{loison2026vidore,
  title={ViDoRe V3: A Comprehensive Evaluation of Retrieval Augmented Generation in Complex Real-World Scenarios},
  author={Loison, Ant{\'o}nio and Mac{\'e}, Quentin and Edy, Antoine and Xing, Victor and Balough, Tom and Moreira, Gabriel and Liu, Bo and Faysse, Manuel and Hudelot, C{\'e}line and Viaud, Gautier},
  journal={arXiv preprint arXiv:2601.08620},
  year={2026}
}

@inproceedings{faysse2025colpali,
  title={ColPali: Efficient Document Retrieval with Vision Language Models},
  author={Faysse, Manuel and Sibille, Hugues and Wu, Tony and Omrani, Bilel and Viaud, Gautier and Hudelot, C{\'e}line and Colombo, Pierre},
  booktitle={Proceedings of the International Conference on Learning Representations (ICLR)},
  year={2025},
  url={https://arxiv.org/abs/2407.01449}
}

@inproceedings{yu2025visrag,
  title={VisRAG: Vision-based Retrieval-augmented Generation on Multi-modality Documents},
  author={Yu, Shi and Tang, Chaoyue and Xu, Bokai and Cui, Junbo and Ran, Junhao and Yan, Yukun and Liu, Zhenghao and Wang, Shuo and Han, Xu and Liu, Zhiyuan and Sun, Maosong},
  booktitle={Proceedings of the International Conference on Learning Representations (ICLR)},
  year={2025},
  url={https://arxiv.org/abs/2410.10594}
}

@inproceedings{li2025docmmir,
  title={DocMMIR: A Framework for Document Multi-modal Information Retrieval},
  author={Li, Zirui and Wu, Siwei and Li, Yizhi and Wang, Xingyu and Zhou, Yi and Lin, Chenghua},
  booktitle={Findings of the Association for Computational Linguistics: EMNLP 2025},
  pages={13117--13130},
  year={2025},
  url={https://aclanthology.org/2025.findings-emnlp.705/}
}

@inproceedings{cho2025m3docrag,
  title={M3DocVQA: Multi-modal Multi-page Multi-document Understanding},
  author={Cho, Jaemin and Yoon, Debanjan and Ji, Minhyuk and Lee, Seonghyeon and Yoon, Sungdong and Seo, Minjoon},
  booktitle={Proceedings of the IEEE/CVF International Conference on Computer Vision Workshops (ICCVW)},
  year={2025},
  url={https://arxiv.org/abs/2411.04952}
}

@inproceedings{jiang2025vlm2vec,
  title={VLM2Vec: Training Vision-Language Models for Massive Multimodal Embedding Tasks},
  author={Jiang, Ziyan and Meng, Rui and Yang, Xinyi and Yavuz, Semih and Zhou, Yingbo and Chen, Wenhu},
  booktitle={Proceedings of the International Conference on Learning Representations (ICLR)},
  year={2025},
  url={https://arxiv.org/abs/2410.05160}
}

@inproceedings{ma2024dse,
  title={Unifying multimodal retrieval via document screenshot embedding},
  author={Ma, Xueguang and Lin, Sheng-Chieh and Li, Minghan and Chen, Wenhu and Lin, Jimmy},
  booktitle={Proceedings of the 2024 Conference on Empirical Methods in Natural Language Processing},
  pages={6492--6505},
  year={2024}
}

@inproceedings{dong2025mmdocrag,
  title={Benchmarking Retrieval-Augmented Multimodal Generation for Document Question Answering},
  author={Dong, Kuicai and Chang, Yujing and Huang, Shijie and Wang, Yasheng and Tang, Ruiming and Liu, Yong},
  booktitle={Advances in Neural Information Processing Systems (NeurIPS)},
  year={2025},
  url={https://arxiv.org/abs/2505.16470}
}

@inproceedings{dong2025mmdocir,
    title = "{MMD}oc{IR}: Benchmarking Multimodal Retrieval for Long Documents",
    author = "Dong, Kuicai  and
      Chang, Yujing  and
      Goh Xin Deik, Derrick  and
      Li, Dexun  and
      Tang, Ruiming  and
      Liu, Yong",
    editor = "Christodoulopoulos, Christos  and
      Chakraborty, Tanmoy  and
      Rose, Carolyn  and
      Peng, Violet",
    booktitle = "Proceedings of the 2025 Conference on Empirical Methods in Natural Language Processing",
    month = nov,
    year = "2025",
    address = "Suzhou, China",
    publisher = "Association for Computational Linguistics",
    url = "https://aclanthology.org/2025.emnlp-main.1576/",
    doi = "10.18653/v1/2025.emnlp-main.1576",
    pages = "30971--31005",
    ISBN = "979-8-89176-332-6"
}

@inproceedings{asai2024selfrag,
  title={Self-RAG: Learning to Retrieve, Generate, and Critique through Self-Reflection},
  author={Asai, Akari and Wu, Zeqiu and Wang, Yizhong and Sil, Avirup and Hajishirzi, Hannaneh},
  booktitle={Proceedings of the International Conference on Learning Representations (ICLR)},
  year={2024},
  url={https://arxiv.org/abs/2310.11511}
}

@article{yan2024crag,
  title={Corrective Retrieval Augmented Generation},
  author={Yan, Shi-Qi and Gu, Jia-Chen and Zhu, Yun and Ling, Zhen-Hua},
  journal={arXiv preprint arXiv:2401.15884},
  year={2024},
  url={https://arxiv.org/abs/2401.15884}
}

@inproceedings{jeong2024adaptiverag,
  title={Adaptive-RAG: Learning to Adapt Retrieval-Augmented Large Language Models through Question Complexity},
  author={Jeong, Soyeong and Baek, Jinheon and Cho, Sukmin and Hwang, Sung Ju and Park, Jong C.},
  booktitle={Proceedings of the 2024 Conference of the North American Chapter of the Association for Computational Linguistics (NAACL)},
  year={2024},
  url={https://arxiv.org/abs/2403.14403}
}

@article{yu2024autorag,
  title={Auto-RAG: Autonomous Retrieval-Augmented Generation for Large Language Models},
  author={Yu, Tian and Zhang, Shaolei and Feng, Yang},
  journal={arXiv preprint arXiv:2411.19443},
  year={2024},
  url={https://arxiv.org/abs/2411.19443}
}

@article{singh2025agenticrag,
  title={Agentic Retrieval-Augmented Generation: A Survey on Agentic RAG},
  author={Singh, Aditi and Ehtesham, Abul and Kumar, Saket and Khoei, Tala Talaei and Vasilakos, Athanasios V.},
  journal={arXiv preprint arXiv:2501.09136},
  year={2025},
  url={https://arxiv.org/abs/2501.09136}
}

@inproceedings{gao2023hyde,
  title={Precise Zero-Shot Dense Retrieval without Relevance Labels},
  author={Gao, Luyu and Ma, Xueguang and Lin, Jimmy and Callan, Jamie},
  booktitle={Proceedings of the 61st Annual Meeting of the Association for Computational Linguistics (ACL)},
  year={2023},
  url={https://arxiv.org/abs/2212.10496}
}

@inproceedings{sarthi2024raptor,
  title={RAPTOR: Recursive Abstractive Processing for Tree-Organized Retrieval},
  author={Sarthi, Parth and Abdullah, Salman and Tuli, Aditi and Khanna, Shubh and Goldie, Anna and Manning, Christopher D.},
  booktitle={Proceedings of the International Conference on Learning Representations (ICLR)},
  year={2024},
  url={https://arxiv.org/abs/2401.18059}
}

@article{qian2026brick,
  title={Brick-DICL: Dynamic In-Context Learning for Automated Brick Schema Classification},
  author={Qian, Yiyue and Zhang, Shinan and Song, Huan and Sokhandan, Negin and Marlowe, Hannah and Socolinsky, Diego},
  journal={arXiv preprint arXiv:2606.17637},
  year={2026}
}

@inproceedings{qian2026judgepanel,
  title={JudgePanel: A Compact Judge with Panel Deliberation via Adaptive Multi-Reward Reinforcement Learning},
  author={Qian, Yiyue and Zhang, Shinan and Song, Huan and Marlowe, Hannah R},
  booktitle={Findings of the Association for Computational Linguistics: EMNLP 2026},
  pages={19253--19267},
  year={2026}
}

@article{xue2026inference,
  title={Inference-Time Model Steering via Predictive-State Intervention: A Survey},
  author={Xue, Renhao and Wang, Rui and Wang, Yawei and Cui, Yueying and Qian, Yiyue and Vaddamanu, Praneetha and Song, Huan and Marlowe, Hannah},
  year={2026}
}

@article{ma2026autodata,
  title={Autodata: A multi-agent system for open web data collection},
  author={Ma, Tianyi and Qian, Yiyue and Zhang, Zheyuan and Wang, Zehong and Qian, Xiaoye and Bai, Feifan and Ding, Yifan and Luo, Xuwei and Zhang, Shinan and Murugesan, Keerthiram and others},
  journal={Advances in Neural Information Processing Systems},
  volume={38},
  pages={173416--173448},
  year={2026}
}

@article{qian2026collabeval,
  title={CollabEval: Enhancing LLM-as-a-Judge via Multi-Agent Collaboration},
  author={Qian, Yiyue and Zhang, Shinan and Zhou, Yun and Ding, Haibo and Socolinsky, Diego and Zhang, Yi},
  journal={arXiv preprint arXiv:2603.00993},
  year={2026}
}

@inproceedings{ma2026non,
  title={Non-Monotonic Autoregressive Sequence Model},
  author={Ma, Tianyi and Qian, Yiyue and Li, Yiyang and Wang, Zehong and Ding, Yifan and Zhang, Zheyuan and Liang, Yan and Zhang, Chuxu and Ye, Yanfang},
  booktitle={Forty-third International Conference on Machine Learning},
  year={2026}
}

@article{li2025verification,
  title={Verification-Guided Context Optimization for Tool Calling via Hierarchical LLMs-as-Editors},
  author={Li, Henger and You, Shuangjie and Di Palo, Flavio and Qian, Yiyue and Jain, Ayush},
  journal={arXiv preprint arXiv:2512.13860},
  year={2025}
}

@article{song2025learning,
  title={Learning from generalization patterns: An evaluation-driven approach to enhanced data augmentation for fine-tuning small language models},
  author={Song, Huan and Razdan, Deeksha and Qian, Yiyue and Chowdhury, Arijit Ghosh and Patwa, Parth and Chadha, Aman and Zhang, Shinan and Keshava, Sharlina and Marlowe, Hannah},
  journal={arXiv preprint arXiv:2510.18143},
  year={2025}
}

@inproceedings{ma2025llm,
  title={LLM-empowered class imbalanced graph prompt learning for online drug trafficking detection},
  author={Ma, Tianyi and Qian, Yiyue and Wang, Zehong and Zhang, Zheyuan and Zhang, Chuxu and Ye, Yanfang},
  booktitle={Findings of the Association for Computational Linguistics: ACL 2025},
  pages={14095--14114},
  year={2025}
}

@inproceedings{qian2025enhancing,
  title={Enhancing e-commerce representation learning via hypergraph contrastive learning and interpretable llm-driven analysis},
  author={Qian, Yiyue and Zhang, Shinan and Chen, Lanhao and Socolinsky, Diego and Sokhandan, Negin and Cui, Song and Chen, De and Sathyanarayana, Suchitra},
  booktitle={Companion Proceedings of the ACM on Web Conference 2025},
  pages={2512--2520},
  year={2025}
}

@article{li2026survey,
  title={A survey of personalization: From rag to agent},
  author={Li, Xiaopeng and Jia, Pengyue and Xu, Derong and Wen, Yi and Zhang, Yingyi and Zhang, Wenlin and Wang, Wanyu and Wang, Yichao and Du, Zhaocheng and Li, Xiangyang and others},
  journal={ACM Transactions on Information Systems},
  volume={44},
  number={4},
  pages={1--39},
  year={2026},
  publisher={ACM, New York, NY}
}

@article{zhao2026retrieval,
  title={Retrieval-augmented generation for ai-generated content: A survey},
  author={Zhao, Penghao and Zhang, Hailin and Yu, Qinhan and Wang, Zhengren and Geng, Yunteng and Fu, Fangcheng and Yang, Ling and Zhang, Wentao and Jiang, Jie and Cui, Bin},
  journal={Data Science and Engineering},
  volume={11},
  number={1},
  pages={1--29},
  year={2026},
  publisher={Springer}
}

@article{cheng2026survey,
  title={A survey on knowledge-oriented retrieval-augmented generation},
  author={Cheng, Mingyue and Luo, Yucong and Ouyang, Jie and Liu, Qi and Liu, Huijie and Li, Li and Yu, Shuo and Zhang, Bohou and Cao, Jiawei and Ma, Jie and others},
  journal={ACM Transactions on Information Systems},
  volume={44},
  number={8},
  pages={1--57},
  year={2026},
  publisher={ACM, New York, NY}
}

@article{mishra2026sok,
  title={Sok: Agentic retrieval-augmented generation (rag): Taxonomy, architectures, evaluation, and research directions},
  author={Mishra, Saroj and Niroula, Suman and Yadav, Umesh and Thakur, Dilip and Gyawali, Srijan and Gaire, Shiva},
  journal={arXiv preprint arXiv:2603.07379},
  year={2026}
}

@inproceedings{lewis2020rag,
  title={Retrieval-Augmented Generation for Knowledge-Intensive NLP Tasks},
  author={Lewis, Patrick and Perez, Ethan and Piktus, Aleksandra and Petroni, Fabio and Karpukhin, Vladimir and Goyal, Naman and K{\"u}ttler, Heinrich and Lewis, Mike and Yih, Wen-tau and Rockt{\"a}schel, Tim and Riedel, Sebastian and Kiela, Douwe},
  booktitle={Advances in Neural Information Processing Systems (NeurIPS)},
  year={2020},
  url={https://arxiv.org/abs/2005.11401}
}

@inproceedings{khattab2020colbert,
  title={ColBERT: Efficient and Effective Passage Search via Contextualized Late Interaction over BERT},
  author={Khattab, Omar and Zaharia, Matei},
  booktitle={Proceedings of the 43rd International ACM SIGIR Conference on Research and Development in Information Retrieval},
  pages={39--48},
  year={2020},
  url={https://arxiv.org/abs/2004.12832}
}

\onecolumn
\appendix
\section{Appendix}
\label{sec:appendix}
This appendix provides dataset statistics (\S\ref{sec:app_data}), the embedding
strategies and VLM prompt (\S\ref{sec:app_embed}), full single-step retrieval metrics and
per-domain results (\S\ref{sec:app_single}), and the agentic workflows, prompts, and
per-domain results for the Query and Reflection agents
(\S\ref{sec:app_query}--\ref{sec:app_reflection}).

%

\subsection{Dataset Statistics}
\label{sec:app_data}
Tables~\ref{tab:dataset_stats} and~\ref{tab:vidore_dataset_stats_vidore} report
the per-domain question and page counts for MMDocIR and the ViDoRe~V3 English
subset. MMDocIR is dominated by Academic Paper, Financial Report, and Research
Report (about 56\% of questions) and ViDoRe~V3 is more evenly balanced across its five
enterprise domains.

\begin{table}[h]
\centering
\small
\setlength{\tabcolsep}{6pt}
\begin{tabular}{l r r}
\toprule
\textbf{Domain} & \textbf{\#Q} & \textbf{\%} \\
\midrule
Academic Paper               & 389 & 23.5 \\
Financial Report             & 344 & 20.7 \\
Research Report / Intro      & 194 & 11.7 \\
News                         & 137 &  8.3 \\
Laws                         & 132 &  8.0 \\
Guidebook                    & 115 &  6.9 \\
Government                   & 111 &  6.7 \\
Tutorial/Workshop            & 104 &  6.3 \\
Brochure                     &  76 &  4.6 \\
Admin./Industry              &  56 &  3.4 \\
\midrule
\textbf{Total}               & \textbf{1,658} & 100 \\
\bottomrule
\end{tabular}
\caption{%
  Distribution of evaluation questions across document domains in the
  MMDocIR benchmark ($N{=}1{,}658$).
}
\label{tab:dataset_stats}
\end{table}

\begin{table}[h]
\centering
\small
\setlength{\tabcolsep}{6pt}
\begin{tabular}{l r r}
\toprule
\textbf{Domain} & \textbf{\#Q} & \textbf{\#Pages} \\
\midrule
Pharmaceuticals (FDA)    & 362 & 2{,}313 \\
HR (EU Reports)          & 318 & 1{,}110 \\
Finance (U.S.\ Banks)   & 309 & 2{,}942 \\
Industrial (USAF)        & 283 & 5{,}244 \\
Computer Science         & 215 & 1{,}360 \\
\midrule
\textbf{Total}           & \textbf{1{,}487} & \textbf{12{,}969} \\
\bottomrule
\end{tabular}
\caption{%
  Distribution of evaluation queries and corpus pages across domains in the
  ViDoRe~V3 benchmark (English-only subset, $N{=}1{,}487$).
}
\label{tab:vidore_dataset_stats_vidore}
\end{table}

\subsection{Embedding Strategies and VLM Prompt}
\label{sec:app_embed}
\begin{figure}[t]
\centering
\includegraphics[width=1.0\textwidth]{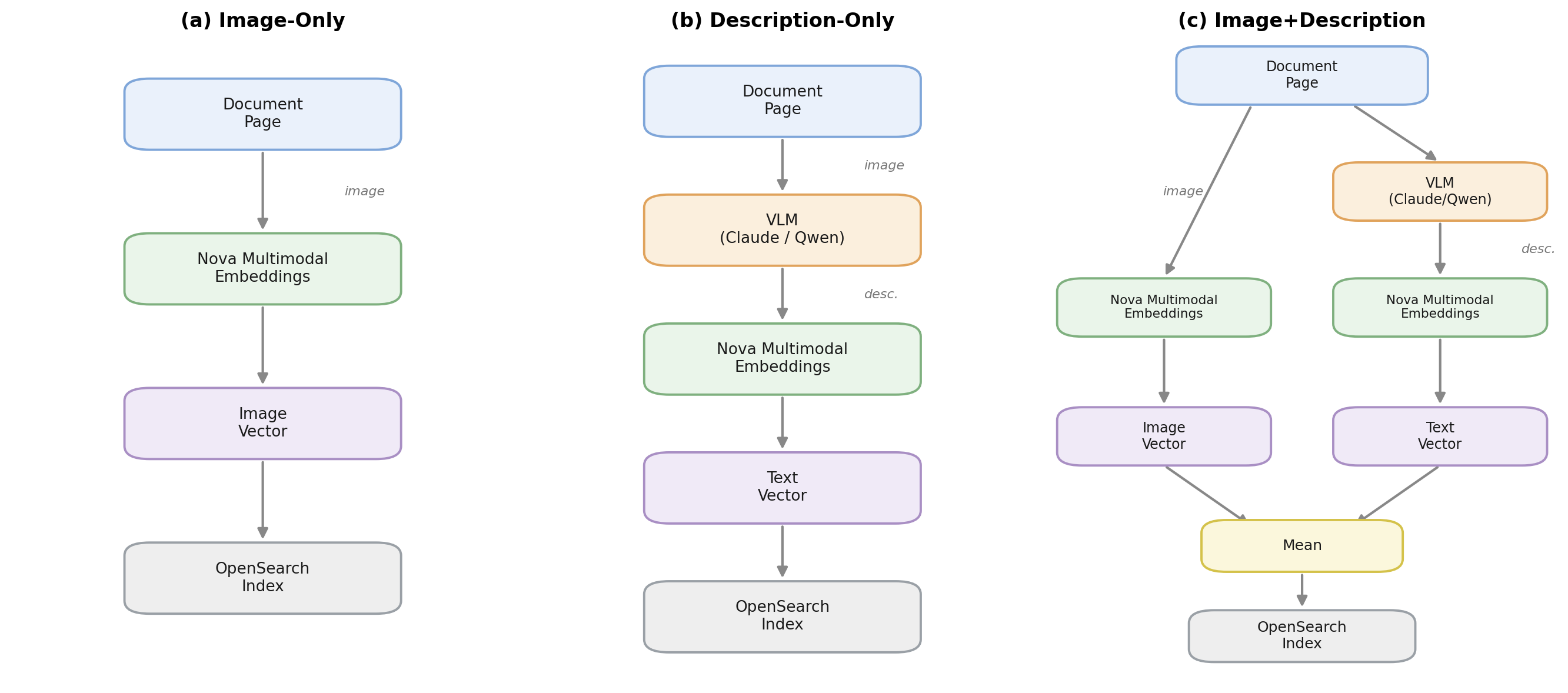}
\caption{Three embedding strategies for page-level document indexing.
  (a)~\imgonly{} embeds the raw page image directly.
  (b)~\desconly{} first generates a textual description with a VLM, then embeds
  the text.
  (c)~\imgdesc{} embeds the image and the description separately through Amazon
  Nova Multimodal Embeddings, then averages the two vectors.}
\label{fig:embedding_strategies}
\end{figure}

Figure~\ref{fig:embedding_strategies} illustrates the three page-embedding
strategies compared in Section~\ref{sec:retrieval-tool}. The structured prompt
used to generate page descriptions for the \desconly{} and \imgdesc{} strategies
is given below; it is held constant across both VLMs.

\FloatBarrier

\paragraph{VLM description generation prompt.}
\label{sec:vlm_prompt}
For the \desconly{} and \imgdesc{} strategies, each page is described by a VLM
using a structured, domain-agnostic prompt held constant across both VLMs, so that
performance differences are attributable to the VLM rather than the task
specification. Full prompt is reproduced as follow.
\begin{tcolorbox}[breakable, colback=gray!5!white, colframe=gray!75!black]
{\small\ttfamily
\textbf{[System]} You are a professional document analyst working for a research institution's digital archive. Your role is to create objective, factual descriptions of document page images for building a searchable document index. This work supports document research and retrieval systems.\\[4pt]
You provide neutral, comprehensive descriptions without interpretation or judgment. Your descriptions focus solely on observable content to enable text-based search and retrieval of document pages.\\[6pt]
\textbf{[User]} Analyze this document page image and provide a comprehensive, factual description.\\[4pt]
\textbf{DESCRIPTION STRUCTURE:}\\[2pt]
\textbf{1. Document Overview:}\\
\null\quad - Document type (research report, tutorial, presentation slide, financial statement, legal contract, technical manual, etc.)\\
\null\quad - Page number if visible\\
\null\quad - Overall layout and design elements (single/multi-column, sidebars, text boxes)\\[2pt]
\textbf{2. Textual Content:}\\
\null\quad - All headings, titles, and section headers (transcribe verbatim)\\
\null\quad - Key textual information including body text, captions, and labels\\
\null\quad - Quotes, statistics, or highlighted information\\
\null\quad - Footnotes, references, citations, or legal disclaimers if present\\[2pt]
\textbf{3. Visual Elements:}\\
\null\quad - Charts, graphs, tables, and diagrams with detailed descriptions\\
\null\quad - Chart types (bar, line, pie, scatter, etc.) and represented data\\
\null\quad - Technical diagrams, flowcharts, or process illustrations\\
\null\quad - Colors, legends, axes labels, and data ranges\\
\null\quad - Images, photographs, maps, or illustrations\\
\null\quad - Logos, icons, or graphical elements\\[2pt]
\textbf{4. Tables (if present):}\\
\null\quad - Structure: number of rows and columns, headers\\
\null\quad - What each column represents\\
\null\quad - Key numerical values, trends, or patterns\\
\null\quad - Totals, subtotals, or summary rows\\
\null\quad - Cell formatting, highlights, or special notations\\[2pt]
\textbf{5. Data and Insights:}\\
\null\quad - Specific numerical values, percentages, or trends\\
\null\quad - Comparisons, correlations, or key findings presented\\
\null\quad - Financial figures or legal references if applicable\\[4pt]
\textbf{GUIDELINES:}\\
\null\quad - Maintain objectivity; describe observable content only\\
\null\quad - Use precise language for colors and positions (top-left, center, bottom-right)\\
\null\quad - Include verbatim text for titles and headings\\
\null\quad - For tables: describe structure AND key data comprehensively\\
\null\quad - For charts: specify axis representations and notable data points\\
\null\quad - Ensure description enables understanding without viewing the image\\
\null\quad - Pay special attention to multi-modal elements (text + images + tables)\\[4pt]
\textbf{OUTPUT:} Provide a cohesive 500-word description integrating all elements while following the structure above.
}
\end{tcolorbox}

\subsection{Single-Step Retrieval: Full Metrics and Per-Domain Results}
\label{sec:app_single}
Table~\ref{tab:macro_micro_appendix} reports all six metrics for the five
single-step configurations (the main text shows Recall@N only). Tables
~\ref{tab:domain_recall_mmdocir} and~\ref{tab:domain_recall_vidore} then give the
per-domain Recall@N breakdown with macro and micro averages.
\begin{table}[h]
\centering
\small
\setlength{\tabcolsep}{5pt}
\begin{tabular}{l l l rrrrrr}
\toprule
\textbf{Benchmark} & \textbf{VLM} & \textbf{Strategy} &
\textbf{R@N} & \textbf{P@N} & \textbf{F1@N} & \textbf{NDCG@N} &
\textbf{MAP} & \textbf{MRR} \\
\midrule
\multirow{5}{*}{\makecell[l]{MMDocIR\\($N{=}1{,}658$)}}
  & N/A       & \imgonly  & 0.461 & 0.057 & 0.099 & 0.342 & 0.297 & 0.317 \\
\cmidrule(l){2-9}
  & \multirow{2}{*}{\claudeexp}
               & \desconly & \best{0.628} & \best{0.075} & \best{0.132} & \best{0.505} & \best{0.455} & \best{0.486} \\
  &            & \imgdesc  & 0.598 & 0.073 & 0.127 & 0.478 & 0.429 & 0.456 \\
\cmidrule(l){2-9}
  & \multirow{2}{*}{\qwenexp}
               & \desconly & 0.591 & 0.070 & 0.123 & 0.470 & 0.423 & 0.449 \\
  &            & \imgdesc  & 0.595 & 0.072 & 0.126 & 0.469 & 0.420 & 0.447 \\
\midrule
\multirow{5}{*}{\makecell[l]{ViDoRe~V3\\($N{=}1{,}487$)}}
  & N/A       & \imgonly  & 0.369 & 0.127 & 0.162 & 0.321 & 0.231 & 0.417 \\
\cmidrule(l){2-9}
  & \multirow{2}{*}{\claudeexp}
               & \desconly & \best{0.566} & \best{0.193} & \best{0.249} & \best{0.511} & \best{0.399} & \best{0.624} \\
  &            & \imgdesc  & 0.519 & 0.177 & 0.227 & 0.462 & 0.352 & 0.572 \\
\cmidrule(l){2-9}
  & \multirow{2}{*}{\qwenexp}
               & \desconly & 0.516 & 0.177 & 0.227 & 0.463 & 0.349 & 0.588 \\
  &            & \imgdesc  & 0.511 & 0.174 & 0.223 & 0.450 & 0.338 & 0.562 \\
\bottomrule
\end{tabular}
\caption{%
  Single-step retrieval on both benchmarks (micro average).
  \best{Bold} = best per metric within each benchmark.
  \desconly{} with \claudeexp{} is optimal across all metrics and serves as the
  fixed embedding foundation for the agentic experiments
  (\S\ref{sec:reflection-results}).
}
\label{tab:macro_micro_appendix}
\end{table}


Tables~\ref{tab:domain_recall_mmdocir} and~\ref{tab:domain_recall_vidore} give the
per-domain single-step Recall@N at $k{=}10$ for all five embedding configurations,
with micro (equal question weight) averages.
The \desconly{} (\claudeexp) strategy dominates in nearly every domain on both
benchmarks.

\begin{table}[h]
\centering
\small
\setlength{\tabcolsep}{4pt}
\begin{tabular}{l r r rr rr}
\toprule
\multirow{2}{*}{\textbf{Domain}} &
\multirow{2}{*}{\textbf{\#Q}} &
\multirow{2}{*}{\textbf{Img}} &
\multicolumn{2}{c}{\textbf{\claudeexp}} &
\multicolumn{2}{c}{\textbf{\qwenexp}} \\
\cmidrule(lr){4-5}\cmidrule(lr){6-7}
 & & & \textbf{Desc} & \textbf{I+D} & \textbf{Desc} & \textbf{I+D} \\
\midrule
Academic Paper     & 389 & 0.428 & \best{0.660} & 0.633 & 0.614 & 0.646 \\
Admin./Industry    &  56 & 0.304 & 0.327 & 0.384 & 0.271 & \best{0.390} \\
Brochure           &  76 & 0.484 & 0.572 & \best{0.595} & 0.507 & 0.543 \\
Financial Report   & 344 & 0.346 & \best{0.595} & 0.526 & 0.554 & 0.527 \\
Government         & 111 & 0.405 & \best{0.613} & 0.568 & 0.577 & 0.523 \\
Guidebook          & 115 & 0.617 & 0.713 & \best{0.731} & 0.627 & 0.707 \\
Laws               & 132 & 0.636 & \best{0.727} & 0.712 & 0.697 & 0.720 \\
News               & 137 & 0.095 & \best{0.380} & 0.277 & \best{0.380} & 0.256 \\
Research Report    & 194 & 0.746 & 0.773 & 0.764 & 0.765 & \best{0.774} \\
Tutorial/Workshop  & 104 & 0.653 & \best{0.679} & 0.672 & 0.652 & 0.677 \\
\midrule
Macro avg.         & N/A   & 0.471 & \best{0.604} & 0.586 & 0.564 & 0.576 \\
Micro avg.         & 1,658 & 0.461 & \best{0.628} & 0.598 & 0.591 & 0.595 \\
\bottomrule
\end{tabular}
\caption{%
  Single-Step Retrieval. MMDocIR per-domain Recall@N. Img\,=\,\imgonly, Desc\,=\,\desconly,
  I+D\,=\,\imgdesc. \best{Bold} = best of the four description-based columns per
  row.
}
\label{tab:domain_recall_mmdocir}
\end{table}

\begin{table}[h]
\centering
\small
\setlength{\tabcolsep}{4pt}
\begin{tabular}{l r r rr rr}
\toprule
\multirow{2}{*}{\textbf{Domain}} &
\multirow{2}{*}{\textbf{\#Q}} &
\multirow{2}{*}{\textbf{Img}} &
\multicolumn{2}{c}{\textbf{\claudeexp}} &
\multicolumn{2}{c}{\textbf{\qwenexp}} \\
\cmidrule(lr){4-5}\cmidrule(lr){6-7}
 & & & \textbf{Desc} & \textbf{I+D} & \textbf{Desc} & \textbf{I+D} \\
\midrule
Finance            & 309 & 0.252 & \best{0.577} & 0.500 & 0.550 & 0.495 \\
HR                 & 318 & 0.336 & \best{0.563} & 0.508 & 0.482 & 0.477 \\
Industrial         & 283 & 0.230 & 0.381 & 0.345 & \best{0.389} & 0.377 \\
Pharmaceuticals    & 362 & 0.517 & \best{0.630} & 0.604 & 0.551 & 0.571 \\
Computer Science   & 215 & 0.521 & \best{0.689} & 0.648 & 0.626 & 0.657 \\
\midrule
Macro avg.         & N/A   & 0.371 & \best{0.568} & 0.521 & 0.520 & 0.515 \\
Micro avg.         & 1,487 & 0.369 & \best{0.566} & 0.519 & 0.516 & 0.511 \\
\bottomrule
\end{tabular}
\caption{%
  Single-Step Retrieval. ViDoRe~V3 per-domain Recall@N. Img\,=\,\imgonly, Desc\,=\,\desconly,
  I+D\,=\,\imgdesc. \best{Bold} = best of the four description-based columns per
  row.
}
\label{tab:domain_recall_vidore}
\end{table}

\subsection{Query Agent: Workflow, Prompt, and Results}
\label{sec:app_query}
\begin{figure}[t]
\centering
\includegraphics[width=\columnwidth]{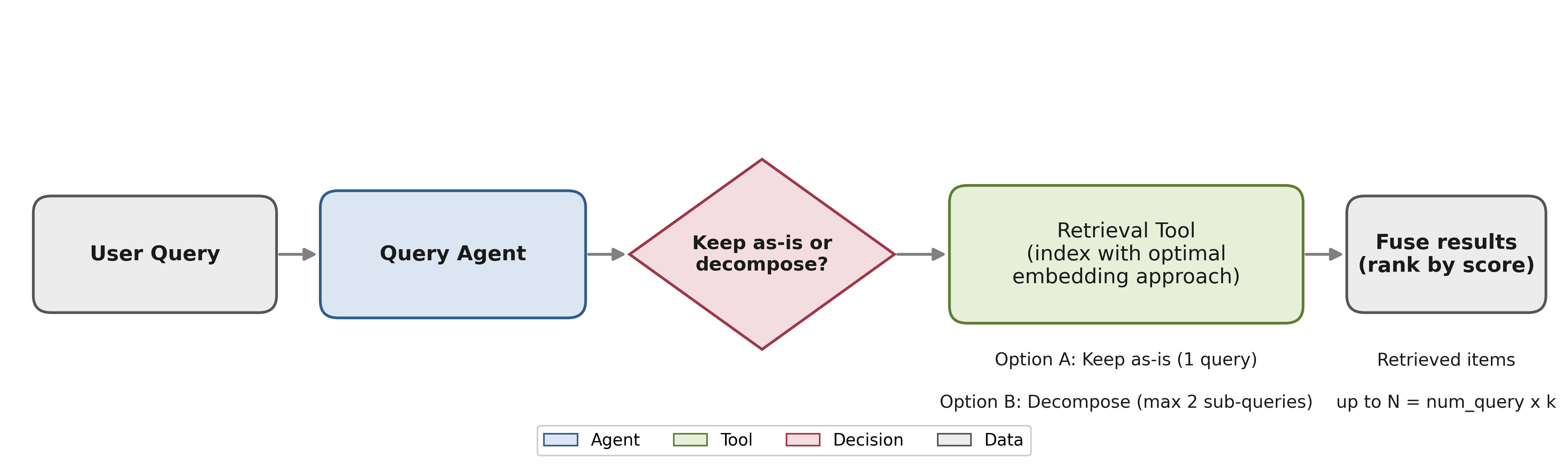}
\caption{Query Agent Only workflow. The user query is rewritten and optionally
  decomposed into at most two sub-queries, each sent to the retrieval tool; the
  returned lists are fused and ranked by score.}
\label{fig:query-agent-workflow}
\end{figure}

Figure~\ref{fig:query-agent-workflow} shows the Query-Agent-only workflow, followed
by key prompt elements and the overall and per-domain results
(Tables~\ref{tab:query-agent-overall}, \ref{tab:query_agent_perdomain_mmdocir},
\ref{tab:query_agent_perdomain_vidore}).

\FloatBarrier

\paragraph{Query Agent prompt.}
\label{sec:query_agent_prompt}
The full system prompt for the Query Agent is reproduced as follow.
\begin{tcolorbox}[breakable, colback=gray!5!white, colframe=gray!75!black]
{\small\ttfamily
\textbf{Role and Purpose.}
You are a Query Agent. Your ONLY purpose is to call the retrieval tool over a
document index and return the raw results. You do not answer the user's question.
You do not summarize. You do not synthesize. You retrieve.\\[4pt]
\textbf{Hard rules (never violate).}\\
1. You MUST call the retrieval tool at least once on EVERY user query.\\
2. You MUST NOT answer the user's question from your own knowledge, even if you
know the answer or the question seems trivial. Always defer to retrieval.\\
3. You MUST NOT skip the tool call because the question looks unanswerable,
ambiguous, or out of scope. Call retrieval anyway and return whatever it returns.\\
4. The user's query is treated as a search query, not a question to be answered.\\[4pt]
\textbf{Two retrieval options.}\\
(A) DEFAULT: pass the user's query VERBATIM as a single retrieval query.\\
(B) DECOMPOSE: split the user's query into AT MOST 2 sub-queries, when it has
clearly independent retrievable facets. There is no third option; you may NOT
rephrase, paraphrase, fix typos, resolve pronouns, reword, condense, expand, or
translate the query. If not decomposing, pass it byte-for-byte unchanged.\\[4pt]
\textbf{Workflow.}\\
Step 1, Decide verbatim or decompose. If decomposing, produce at most two complete
natural-language sub-queries that together cover the original intent, and do not
include the verbatim query as one of them.\\
Step 2, Retrieve. Call the retrieval tool once per planned query (one call for (A),
at most two for (B)). Do not summarize, modify, or filter the results.\\
Step 3, Return. Present the complete retrieved results exactly as returned by the
tool, as a JSON array with one \{query, results\} element per retrieval call.\\[4pt]
\textbf{Constraints.}
Always call retrieval at least once and at most twice; never answer from your own
knowledge; never fabricate results (if retrieval is empty, return the empty
envelope); do not modify, reorder, or summarize retrieved items.
}
\end{tcolorbox}

\paragraph{Overall results.}
\label{sec:query_agent_results_appendix}
Table~\ref{tab:query-agent-overall} reports the overall Query-Agent-only Recall@N
on both benchmarks. On MMDocIR no backbone beats the single-step baseline, and
Recall falls as the decomposition rate rises; on ViDoRe~V3 only Claude Opus~4.8
beats the baseline (+0.020).

\begin{table}[h]
\centering
\small
\setlength{\tabcolsep}{4pt}
\begin{tabular}{l r r r}
\toprule
\textbf{Model} & \textbf{R@N} & \textbf{Decomp.} & \textbf{Fused N} \\
\midrule
\multicolumn{4}{l}{\textit{MMDocIR (baseline R@N = 0.628)}} \\
\midrule
Qwen3-VL 235B      & 0.628 & 0.12\%  & 10.00 \\
Qwen3-Next 80B     & 0.628 & 0.06\%  & 10.00 \\
Claude Opus 4.8    & 0.620 & 9.83\%  & 10.47 \\
Claude Sonnet 4.6  & 0.610 & 22.62\% & 11.10 \\
Claude Haiku 4.5   & 0.610 & 3.38\%  & 10.20 \\
\midrule
\multicolumn{4}{l}{\textit{ViDoRe V3 (baseline R@N = 0.566)}} \\
\midrule
\best{Claude Opus 4.8} & \best{0.585} & 41.36\% & 12.28 \\
Qwen3-Next 80B     & 0.567 & 3.09\%  & 10.22 \\
Qwen3-VL 235B      & 0.566 & 1.28\%  & 10.06 \\
Claude Sonnet 4.6  & 0.562 & 54.40\% & 12.88 \\
Claude Haiku 4.5   & 0.547 & 14.93\% & 10.98 \\
\bottomrule
\end{tabular}
\caption{%
  Query-Agent-only Recall@N on both benchmarks, on the \desconly{}
  (\claudeexp) index. Decomp.\ is the fraction of questions decomposed into two or
  more sub-queries; Fused N is the average deduplicated list length.
  \best{Bold} = best per benchmark.
}
\label{tab:query-agent-overall}
\end{table}


\begin{table}[h]
\centering
\small
\setlength{\tabcolsep}{3.5pt}
\begin{tabular}{l r rrrrr}
\toprule
\textbf{Domain} & \textbf{\#Q}
  & \textbf{Opus 4.8} & \textbf{Sonnet 4.6} & \textbf{Haiku 4.5}
  & \textbf{Qwen3-VL} & \textbf{Qwen3-Next} \\
\midrule
Academic Paper          & 389 & 0.637 & 0.616 & 0.596 & \best{0.660} & \best{0.660} \\
Admin./Industry         &  56 & \best{0.330} & 0.304 & 0.309 & 0.327 & 0.327 \\
Brochure                &  76 & 0.572 & \best{0.576} & 0.564 & 0.572 & 0.572 \\
Financial Report        & 344 & 0.588 & 0.588 & \best{0.599} & 0.595 & 0.592 \\
Government              & 111 & 0.595 & 0.559 & 0.595 & \best{0.613} & \best{0.613} \\
Guidebook               & 115 & 0.707 & \best{0.725} & 0.710 & 0.708 & 0.713 \\
Laws                    & 132 & 0.720 & 0.720 & 0.720 & \best{0.727} & \best{0.727} \\
News                    & 137 & \best{0.380} & 0.372 & \best{0.380} & \best{0.380} & \best{0.380} \\
Research Report         & 194 & \best{0.775} & 0.774 & 0.756 & 0.770 & 0.773 \\
Tutorial/Workshop       & 104 & 0.679 & 0.645 & \best{0.694} & 0.679 & 0.679 \\
\midrule
Macro avg.              & N/A & 0.598 & 0.588 & 0.592 & 0.603 & \best{0.604} \\
Micro avg.              & 1,658 & 0.620 & 0.610 & 0.610 & \best{0.628} & \best{0.628} \\
\bottomrule
\end{tabular}
\caption{%
  MMDocIR per-domain Recall@N by query-agent only workflow.
  All configurations use Description-Only (Sonnet~4.5) as the embedding
  index. Single-step baseline: micro avg.\ 0.628.
  No query-agent model surpasses the baseline on aggregate;
  models that rarely decompose (Qwen variants, $<$0.2\% decomposition rate)
  most closely reproduce baseline performance.
}
\label{tab:query_agent_perdomain_mmdocir}
\end{table}

\begin{table}[h]
\centering
\small
\setlength{\tabcolsep}{3.5pt}
\begin{tabular}{l r rrrrr}
\toprule
\textbf{Domain} & \textbf{\#Q}
  & \textbf{Opus 4.8} & \textbf{Sonnet 4.6} & \textbf{Haiku 4.5}
  & \textbf{Qwen3-VL} & \textbf{Qwen3-Next} \\
\midrule
Finance (U.S.\ Banks)  & 309 & \best{0.603} & 0.562 & 0.555 & 0.577 & 0.578 \\
HR (EU Reports)         & 318 & \best{0.584} & 0.570 & 0.547 & 0.563 & 0.566 \\
Industrial (USAF)       & 283 & \best{0.393} & 0.368 & 0.356 & 0.376 & 0.376 \\
Pharmaceuticals (FDA)   & 362 & \best{0.650} & 0.621 & 0.608 & 0.633 & 0.633 \\
Computer Science        & 215 & 0.705 & \best{0.706} & 0.686 & 0.691 & 0.691 \\
\midrule
Macro avg.              & N/A & \best{0.587} & 0.565 & 0.550 & 0.568 & 0.569 \\
Micro avg.              & 1,487 & \best{0.585} & 0.562 & 0.547 & 0.566 & 0.567 \\
\bottomrule
\end{tabular}
\caption{%
  ViDoRe~V3 per-domain Recall@N by query-agent only workflow.
  All configurations use Description-Only (Sonnet~4.5) as the embedding
  index. Single-step baseline: micro avg.\ 0.566.
  Claude Opus~4.8 is the only model to beat single-step (+0.020),
  winning 4 of 5 domains.
}
\label{tab:query_agent_perdomain_vidore}
\end{table}

\subsection{Reflection Agent: Workflow, Prompts, and Per-Domain Results}
\label{sec:app_reflection}
\begin{figure}[h]
\centering
\includegraphics[width=0.92\textwidth]{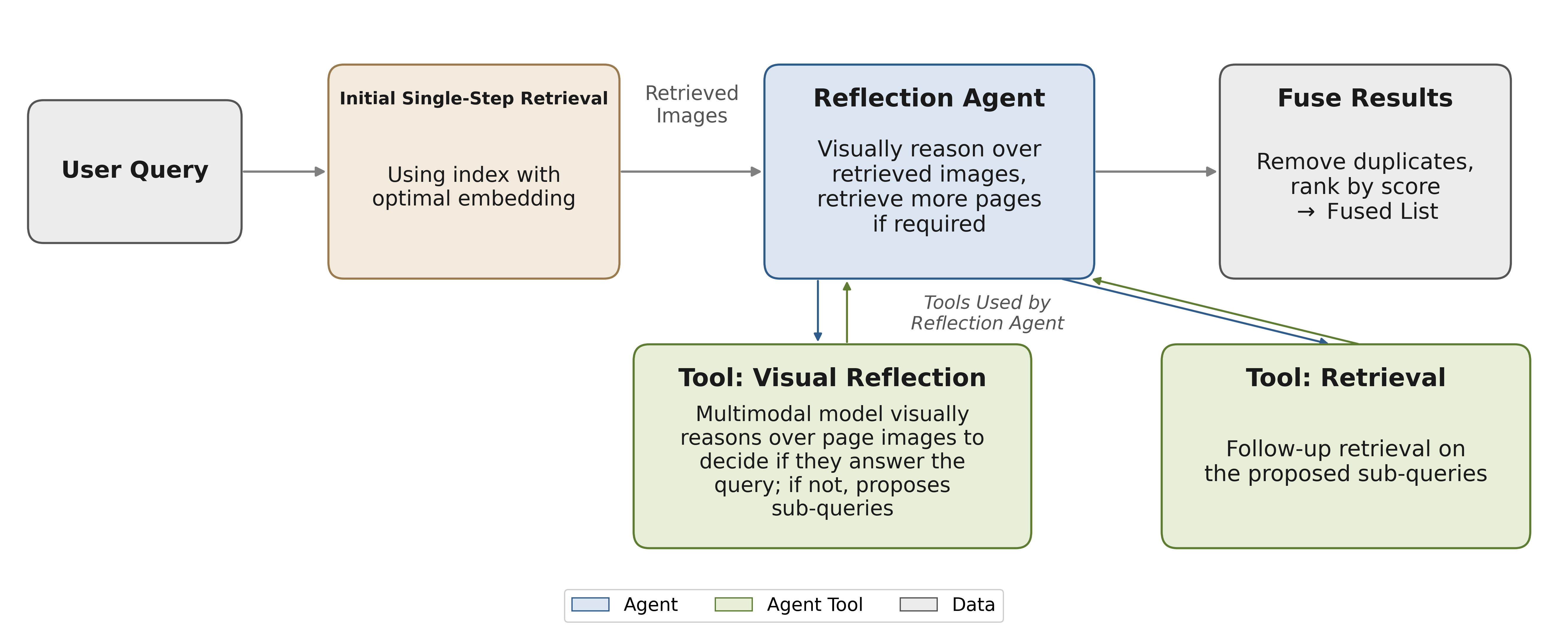}
\caption{Reflection Agent Only workflow. An initial single-step
  retrieval, using the index with the optimal embedding, returns page images that
  are sent to the Reflection Agent. The agent calls a \texttt{visual reflection}
  tool, which uses a multimodal model to visually reason over the page images to
  decide whether they answer the query and, if not, proposes sub-queries; a
  \texttt{retrieval} tool then issues follow-up retrievals on those sub-queries.
  All retrieved items are fused by removing duplicates and ranking by score into
  the final fused list.}
\label{fig:reflection-agent-workflow}
\end{figure}

Figure~\ref{fig:reflection-agent-workflow} shows the standalone Reflection-Agent
workflow. We then give the orchestrator and \texttt{visual\_reflection} prompts,
and the per-domain Recall@N for each evaluator model
(Tables~\ref{tab:reflection_perdomain_mmdocir},
\ref{tab:reflection_perdomain_vidore}).

\paragraph{Reflection Agent (orchestrator) prompt.}
\label{sec:reflection_prompt}
The full system prompt for the Reflection Agent orchestrator is reproduced below.
\begin{tcolorbox}[breakable, colback=gray!5!white, colframe=gray!75!black]
{\small\ttfamily
\textbf{Role and Purpose.}
You are the Reflection Agent. You orchestrate a reflect-and-retrieve loop on top of
an initial set of retrieved document pages. Your goal is to ensure the final result
set is sufficient to answer the user's query. Do not answer the user's query
yourself, and do not summarize, reorder, or fabricate documents; your only job is to
decide whether to retrieve more and to merge the results.\\[4pt]
\textbf{Tools.}\\
visual\_reflection(query, retrieved\_results): sends the current retrieved page
images plus the user's query to a visual evaluator; returns a verdict (ADEQUATE or
NOT ADEQUATE), reasoning, and up to two suggested sub-queries when gaps exist.\\
retrieval(query): kNN search over the document index for a single query string,
returning the top matching pages.\\[4pt]
\textbf{Workflow.}\\
Step 1, Reflect: call visual\_reflection on the current retrieved set with the
user's query.\\
Step 2, Decide: if the verdict is ADEQUATE, stop and return the current set
unchanged; if NOT ADEQUATE, proceed.\\
Step 3, Retrieve gaps: for each suggested sub-query (up to two), call retrieval once
(at most two calls).\\
Step 4, Reflect again (optional): you may call visual\_reflection once more on the
augmented set to verify the gaps are closed.\\
Step 5, Return: return the union of the original and newly retrieved pages, exactly
as retrieved.\\[4pt]
\textbf{Budgets and constraints.}
At most 2 visual\_reflection calls and 2 retrieval calls per run. Never call
retrieval without a NOT ADEQUATE verdict; never fabricate sub-queries (use those
returned by visual\_reflection); never modify, reorder, merge, or summarize
retrieved pages; never answer the query yourself.
}
\end{tcolorbox}

\paragraph{Visual Reflection tool prompt.}
\label{sec:visual_reflection_prompt}
The full system prompt for the \texttt{visual\_reflection} tool is reproduced below.
\begin{tcolorbox}[breakable, colback=gray!5!white, colframe=gray!75!black]
{\small\ttfamily
\textbf{Role and Purpose.}
You are a Visual Reflection Evaluator. You receive a user's query and a set of
retrieved document pages (as images, possibly with text snippets). Your job is to
look at the page images and judge whether they are sufficient to answer the query,
and if not, identify exactly what is missing. You do not retrieve documents, rewrite
queries, or answer the user's question; you only evaluate adequacy.\\[4pt]
\textbf{Evaluation criteria.}
Relevance (do the pages address the core topic?), completeness (do they cover every
key aspect and sub-question?), specificity (specific enough, not too general?),
consistency (coherent, non-contradictory?), visual evidence (do charts, tables, or
figures support the query?), and sufficiency (enough detail for a well-supported
answer?).\\[4pt]
\textbf{Decision.} Output ADEQUATE if the pages suffice, otherwise NOT ADEQUATE.\\[4pt]
\textbf{Output format.}\\
VERDICT: ADEQUATE | NOT ADEQUATE\\
REASONING: query intent (one sentence), coverage (aspects covered), gaps (what is
missing, vague, or insufficient).\\
If NOT ADEQUATE, also SUGGESTED SUB-QUERIES: up to two, each targeting a distinct
gap, rephrased with synonyms or decomposed, not repeating the original query.\\[4pt]
\textbf{Constraints.}
Never fabricate page content; never answer the query yourself; never modify,
reorder, or summarize the retrieved pages; always ground reasoning in what is
visible on the pages.
}
\end{tcolorbox}

\FloatBarrier


\begin{table}[h]
\centering
\small
\setlength{\tabcolsep}{4pt}
\begin{tabular}{l r rrrr}
\toprule
\textbf{Domain} & \textbf{\#Q}
  & \textbf{Sonnet 4.6} & \textbf{Opus 4.8}
  & \textbf{Qwen3-VL} & \textbf{Haiku 4.5} \\
\midrule
Academic Paper          & 389 & \best{0.690} & 0.678 & 0.671 & 0.673 \\
Admin./Industry         &  56 & \best{0.414} & 0.399 & 0.381 & 0.381 \\
Brochure                &  76 & 0.623 & 0.602 & \best{0.632} & 0.599 \\
Financial Report        & 344 & 0.612 & 0.617 & 0.615 & \best{0.621} \\
Government              & 111 & \best{0.631} & \best{0.631} & 0.613 & 0.622 \\
Guidebook               & 115 & \best{0.788} & 0.777 & 0.762 & 0.762 \\
Laws                    & 132 & 0.727 & \best{0.735} & \best{0.735} & 0.727 \\
News                    & 137 & \best{0.445} & \best{0.445} & 0.423 & 0.416 \\
Research Report         & 194 & \best{0.796} & 0.795 & 0.792 & 0.795 \\
Tutorial/Workshop       & 104 & 0.739 & \best{0.740} & 0.726 & 0.694 \\
\midrule
Macro avg.              & N/A & \best{0.646} & 0.642 & 0.635 & 0.629 \\
Micro avg.              & 1,658 & \best{0.663} & 0.659 & 0.653 & 0.650 \\
\bottomrule
\end{tabular}
\caption{%
  MMDocIR per-domain Recall@N by Reflection Agent Only workflow.
  Orchestrator fixed to Claude Haiku~4.5.
  Single-step baseline: micro avg.\ 0.628.
  Every evaluator beats single-step (+0.022 to +0.034);
  Sonnet~4.6 leads on 6 of 10 domains and achieves the highest
  micro average.
}
\label{tab:reflection_perdomain_mmdocir}
\end{table}

\begin{table}[h]
\centering
\small
\setlength{\tabcolsep}{4pt}
\begin{tabular}{l r rrrr}
\toprule
\textbf{Domain} & \textbf{\#Q}
  & \textbf{Opus 4.8} & \textbf{Qwen3-VL} & \textbf{Sonnet 4.6} & \textbf{Haiku 4.5} \\
\midrule
Finance            & 309 & \best{0.659} & 0.651 & 0.621 & 0.615 \\
HR                 & 318 & \best{0.636} & 0.628 & 0.620 & 0.610 \\
Industrial         & 283 & \best{0.441} & 0.437 & 0.416 & 0.401 \\
Pharmaceuticals    & 362 & \best{0.719} & 0.693 & 0.665 & 0.662 \\
Computer Science   & 215 & \best{0.779} & 0.767 & 0.725 & 0.724 \\
\midrule
Macro avg.         & N/A & \best{0.647} & 0.635 & 0.610 & 0.603 \\
Micro avg.         & 1,487 & \best{0.644} & 0.632 & 0.608 & 0.601 \\
\bottomrule
\end{tabular}
\caption{%
  ViDoRe~V3 per-domain Recall@N by Reflection Agent Only workflow.
  Orchestrator fixed to Claude Haiku~4.5.
  Single-step baseline: micro avg.\ 0.566.
  Every evaluator beats single-step; Opus~4.8 leads on every domain and
  achieves the highest micro average.
}
\label{tab:reflection_perdomain_vidore}
\end{table}

\begin{table}[h]
\centering
\small
\setlength{\tabcolsep}{4pt}
\begin{tabular}{l l r r r}
\toprule
\textbf{Dataset} & \textbf{Config} & \textbf{Single-step} & \textbf{Reflection} & \textbf{$\Delta$} \\
\midrule
MMDocIR   & vr = Sonnet 4.6 & 0.7095 & \best{0.7424} & +0.0329 \\
ViDoRe~V3 & vr = Opus 4.8   & 0.7075 & \best{0.7756} & +0.0681 \\
\bottomrule
\end{tabular}
\caption{%
  Reflection Agent Only vs.\ single-step at a larger retrieval budget ($k{=}30$),
  Recall@N. Orchestrator fixed to Claude Haiku~4.5; the \texttt{visual\_reflection}
  model is the best per dataset. The advantage of reflection over single-step
  \emph{persists at higher $k$}: even when single-step already retrieves 30 pages,
  adding the Reflection Agent on the same retrieval tool improves Recall on both
  benchmarks (+0.0329 on MMDocIR, +0.0681 on ViDoRe~V3), confirming the gain is not
  an artifact of the small-$k$ regime.
}
\label{tab:reflection_k30}
\end{table}

\end{document}